\documentclass[aps,prl,twocolumn,superscriptaddress,nobibnotes,10pt]{revtex4}

\usepackage{amsmath,amssymb}
\usepackage{graphicx}
\begin{document}

\title{A Relation between Neutrino Mass and the Fine-Structure Constant}
\author{Lei Feng}
\email{fenglei@pmo.ac.cn}
\affiliation{Purple Mountain Observatory, Chinese Academy of Sciences,
Nanjing 210023, China}
\affiliation{School of Astronomy and Space Science, University of Science and Technology of China, Hefei 230026, China}
%\affiliation{Joint Center for Particle, Nuclear Physics and Cosmology, Nanjing University -- Purple Mountain Observatory, Nanjing 210023, China}

%\date{\today}

\begin{abstract}
We propose the phenomenological relation
$\Delta m_{21}^2/|\Delta m_{31}^2|=4\alpha_{\mathrm{em}}$
for either neutrino mass ordering, and focus on the normal-ordering
branch preferred by current data. Its value differs from the ratio of
the JUNO best-fit mass-squared differences by $0.87\%$, or approximately
$0.6\sigma$ in an illustrative error estimate that neglects correlations.
If the lightest neutrino is massless, the relation is equivalent to
$m_2/m_3=e/\sqrt{\pi}$. We discuss an inverse-seesaw texture and a
hypothetical hidden sector with Schwinger-like dynamics that can
accommodate this ratio, provided an independent matching condition is
imposed. Neither that condition nor the hidden-sector construction is
derived here. A joint experimental analysis and a complete model are
needed to test the relation and assess its possible origin.
\end{abstract}

\maketitle
\section{Introduction}

The discovery of neutrino oscillations established that at least two neutrino mass eigenstates are massive, providing evidence for physics beyond the minimal Standard Model. Neutrino oscillations originate from the mixing between mass eigenstates and flavor eigenstates, described by the unitary Pontecorvo-Maki-Nakagawa-Sakata (PMNS) mixing matrix. The oscillation parameters of this matrix include three mixing angles
$(\theta_{12},\theta_{23},\theta_{13})$ and one CP-violating phase
$\delta_{\mathrm{CP}}$. The three mixing angles have been measured with
varying precision by solar, atmospheric, reactor, and accelerator
experiments~\cite{SNO,SK,SuperK,IceCube,K2K,MINOS,T2K,OPERA,KamLAND,DoubleChooz,DayaBay,RENO}. However, the leptonic CP phase $\delta_{\mathrm{CP}}$
remains poorly constrained, and determining its value is a primary goal of the upcoming DUNE~\cite{DUNE} and T2HK~\cite{T2HK} programs.

Oscillation experiments measure mass-squared differences rather than absolute masses. There are two possible mass orderings: normal ordering ($m_1 < m_2 < m_3$) and inverted ordering ($m_3 < m_1 < m_2$). Global analyses, including NuFIT~6.1~\cite{NuFIT}, combine these data to determine the oscillation parameters. The JUNO results~\cite{JUNO} have improved the determination of the solar parameters and provided a percent-level determination of $\Delta m_{31}^2$.
 When combined with long-baseline constraints, the data also show a preference for normal ordering~\cite{JUNO,T2KNOvA}.

Determining the absolute neutrino mass remains one of the most important problems in particle physics. KATRIN constrains the effective electron-neutrino mass $m_\beta^2=\sum_i |U_{ei}|^2m_i^2$ to $m_\beta < 0.45\,\mathrm{eV}$ at $90\%$ C.L.~\cite{KATRIN}, while cosmological upper bounds on the sum of neutrino masses are roughly $\sum_i m_i \lesssim 0.07$--$0.11\,\mathrm{eV}$, depending on the cosmological model and data combination~\cite{DESI,DESIalt}. In neutrinoless double-beta decay searches such as KamLAND-Zen~\cite{KamLANDZen}, upper limits on the effective Majorana mass $m_{\beta\beta}$ depend on the nuclear matrix element and other assumptions~\cite{NME}.

Neutrino oscillations only provide two independent mass-squared differences. Certain empirical relations among lepton masses can reduce the degrees of freedom of the lepton masses and have therefore attracted considerable attention. Among them, the earliest and most famous lepton-mass relation is the Koide relation~\cite{Koide}:
\begin{equation}
\frac{m_e+m_\mu+m_\tau}
{\left(\sqrt{m_e}+\sqrt{m_\mu}+\sqrt{m_\tau}\right)^2}
=\frac{2}{3}.
\end{equation}
Reference~\cite{Alikhanov} proposed a simple relation between $\Delta m_{21}^2$ and $\Delta m_{31}^2$:
\begin{equation}
\frac{\sqrt{\Delta m_{31}^2} + \sqrt{\Delta m_{21}^2}}{\sqrt{\Delta m_{31}^2} - \sqrt{\Delta m_{21}^2}} = \sqrt{2},
\label{eq:Alikhanov}
\end{equation}
which is numerically consistent with the JUNO results~\cite{JUNO}. A simple relation among the three neutrino mixing angles was reported in Ref.~\cite{Xing:2026dim}.

These relations are numerically striking, and some of them have
received support from recent neutrino data. However, it is not evident
whether they arise from an underlying symmetry, a dynamical mechanism,
or numerical coincidence. This motivates us to search for an analogous
relation involving known physical constants. After testing, we found that the fine-structure constant $\alpha$ is a particularly promising choice. The fine-structure constant is among the most precisely measured constants in nature~\cite{alpha,PDG}, and it may provide a hint about the origin of neutrino mass.

%the fine-structure constant $\alpha$, one of the most precisely measured constants in nature~\cite{alpha,PDG}, is a particularly promising candidate. %Such a relation may provide a hint about the origin of neutrino mass.

%The numerical agreement of such relations with data does not by itself establish whether they originate from a symmetry, a dynamical mechanism, or a coincidence. This motivates a phenomenological comparison with another dimensionless quantity, the fine-structure constant at zero momentum transfer~\cite{alpha,PDG}.

This work is organized as follows: In Sec.~\ref{sec:relation}, we introduce the new relation between neutrino mass-squared differences and the fine-structure constant. In Sec.~\ref{sec:model}, we present an illustrative toy-model setup that may accommodate this relation based on an inverse-seesaw model with a hidden $U(1)_X$ sector. The summary and conclusions are presented in Sec.~\ref{sec:conclusions}.

\section{A phenomenological relation}
\label{sec:relation}

In this letter, we propose a simple relation between the ratio of the two mass-squared differences and the fine-structure constant,
\begin{equation}
\frac{\Delta m_{21}^2}{|\Delta m_{31}^2|}
= 4\alpha_{\mathrm{em}},
\label{eq:benchmark}
\end{equation}
where $\Delta m_{ij}^2\equiv m_i^2-m_j^2$, $\alpha_{\mathrm{em}}^{-1} = 137.035999206$~\cite{alpha} and $\alpha_{\mathrm{em}}$ denotes
$\alpha_{\mathrm{em}}(0)$ in this letter. %Unless otherwise indicated,
As the data also show a preference for normal ordering~\cite{JUNO,T2KNOvA}, we focus on the normal-ordering (NO) branch in this letter.

To compare with the current measurements, we use the JUNO 207.2-day
normal-ordering results~\cite{JUNO},
\begin{equation}
\begin{aligned}
\Delta m_{21}^2 &= (7.388 \pm 0.078)\times 10^{-5}\,\mathrm{eV}^2, \\
\Delta m_{31}^2 &= (2.509_{-0.025}^{+0.027})\times 10^{-3}\,\mathrm{eV}^2,
\end{aligned}
\label{eq:JUNO}
\end{equation}
In the determination of $\Delta m_{31}^2$, the JUNO fit uses a Daya Bay
constraint to select the physical minimum for each ordering~\cite{JUNO}.
The ratio of the quoted central values is
\begin{equation}
R_\nu^{\mathrm{exp}} \equiv \frac{\Delta m_{21}^2}{\Delta m_{31}^2}
= 0.029446.
\label{eq:Rexp}
\end{equation}
For an illustrative uncertainty estimate, we neglect correlations and
symmetrize the uncertainty on $\Delta m_{31}^2$ to
$0.026\times10^{-3}\,\mathrm{eV}^2$. First-order error propagation then
gives $\sigma_R\simeq0.000436$. The predicted ratio
$4\alpha_{\mathrm{em}}=0.029189$ differs from the central value by
$0.87\%$, or approximately $0.6\sigma$ under these assumptions.
The experimental mass-squared differences may be correlated. A quantitative compatibility test requires the joint
likelihood or covariance, including the asymmetric uncertainties.

\begin{figure}[htbp]
  \centering
  \includegraphics[width=\columnwidth]{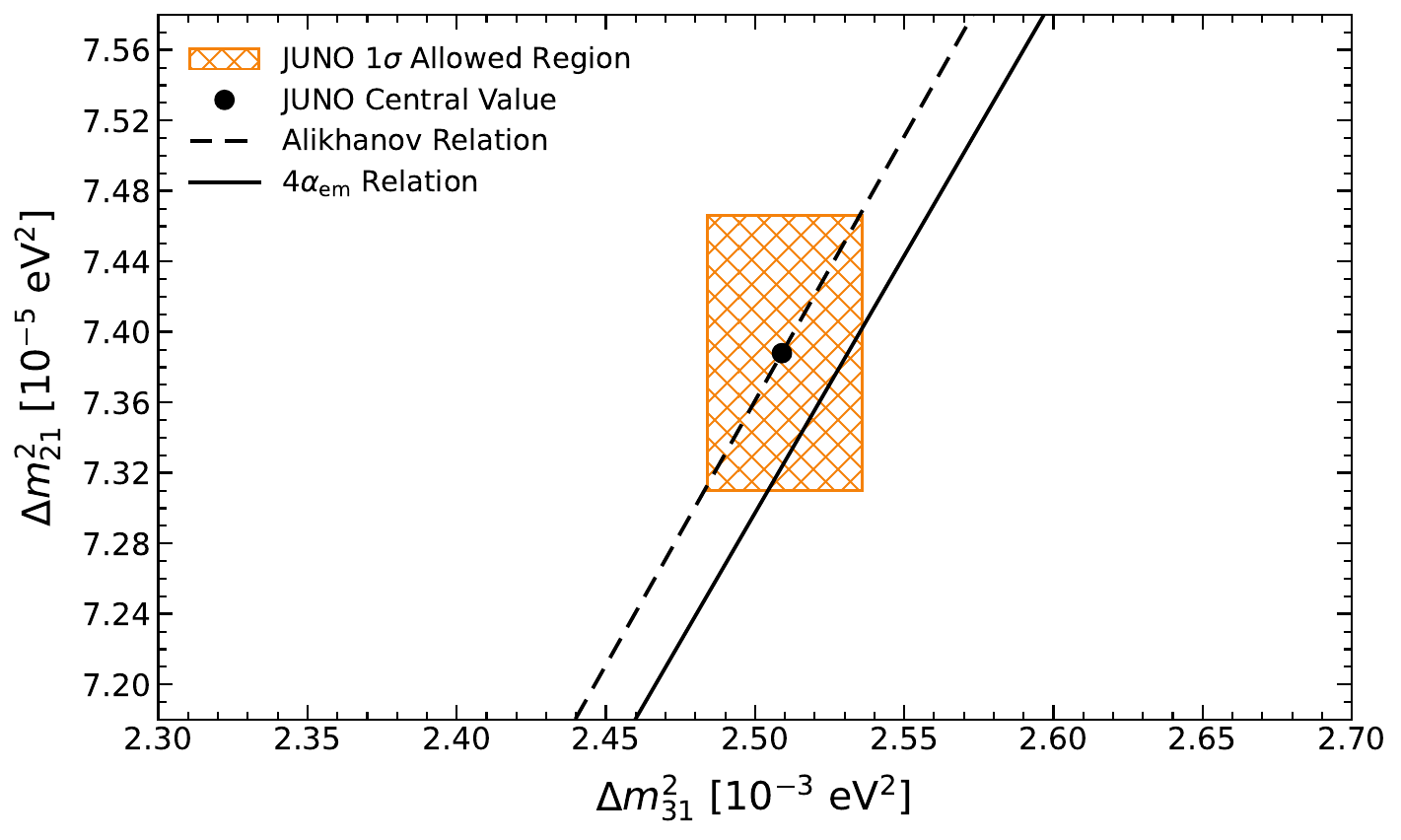}
  \caption{The proposed relation (solid), the Alikhanov relation (dashed), and the JUNO best-fit point (dot). The rectangle denotes the product of the quoted marginal $1\sigma$ intervals, not a joint confidence region.}
  \label{fig:relation}
\end{figure}

The Alikhanov relation in Eq.~\eqref{eq:Alikhanov} is equivalent to
$\Delta m_{21}^2/\Delta m_{31}^2=(3-2\sqrt2)^2=17-12\sqrt2
\simeq0.029437$~\cite{Alikhanov}, which differs from the JUNO central value by only
$0.03\%$. This is closer to the data than Eq.~\eqref{eq:benchmark},
which differs by $0.87\%$. Their separation is approximately
$0.57\sigma$ using the illustrative independent-error estimate above.
A joint likelihood is needed for a quantitative comparison.

In natural Heaviside--Lorentz units, with the on-shell electromagnetic
coupling $e$ defined by $e^2=4\pi\alpha_{\mathrm{em}}(0)$,
\begin{equation}
4\alpha_{\mathrm{em}} = \frac{e^2}{\pi},
\label{eq:e2pi}
\end{equation}
This rewriting is an algebraic identity and does not by itself imply a
gauge-dynamical origin.

If $m_1=0$, then $\Delta m_{31}^2=m_3^2$ and
$\Delta m_{21}^2=m_2^2$.
Using the two JUNO central values separately gives
\begin{equation}
\begin{aligned}
m_2&=\sqrt{\Delta m_{21}^2} \simeq 0.008595\ \mathrm{eV}, \\
m_3&=\sqrt{\Delta m_{31}^2} \simeq 0.05009\ \mathrm{eV}.
\end{aligned}
\end{equation}
These central values are not required to satisfy the proposed relation
exactly. For example, imposing Eq.~\eqref{eq:benchmark} at the central
value of $\Delta m_{31}^2$ gives
$\Delta m_{21}^2=7.3236\times10^{-5}\,\mathrm{eV}^2$.
Under the assumption $m_1=0$, the relation in
Eq.~\eqref{eq:benchmark} is equivalent to the mass-ratio relation
\begin{equation}
\frac{m_2}{m_3}=2\sqrt{\alpha_{\mathrm{em}}}= \frac{e}{\sqrt{\pi}}.
\label{eq:massratio}
\end{equation}
The assumption $m_1=0$ is not implied by oscillation data. For nonzero
$m_1$, the relation should be read as a constraint on
the mass-squared-difference ratio; equivalently,
\begin{equation}
\left(\frac{m_2}{m_3}\right)^2
=
4\alpha_{\mathrm{em}}
+
\left(1-4\alpha_{\mathrm{em}}\right)
\left(\frac{m_1}{m_3}\right)^2.
\label{eq:m2m3_nonzero_m1}
\end{equation}
%and the simple $4\alpha_{\mathrm{em}}$ relation holds only when $m_1=0$.

The physical origin of this relation remains an open question. It takes
a simpler form when $m_1=0$, which we adopt as an illustrative
assumption in the toy-model realization discussed below.

\section{A possible toy-model realization}
\label{sec:model}

What follows is an illustrative toy model that may reproduce this
relation at leading order under additional assumptions, rather than a
complete ultraviolet theory. The inverse seesaw is chosen because its rank-two structure naturally yields one massless eigenstate.
In the basis $(\nu_L, N^c, S)$, the inverse-seesaw mass matrix is~\cite{MohapatraValle,Deppisch}
%We introduce two pairs of singlet fermions; the resulting rank-two light-neutrino mass matrix has one vanishing eigenvalue at tree level.
%In the basis $(\nu_L, N^c, S)$, the inverse-seesaw mass matrix
\begin{equation}
\mathcal{M} =
\begin{pmatrix}
0 & m_D & 0 \\
m_D^T & 0 & M \\
0 & M^T & \mu
\end{pmatrix},
\label{eq:massmatrix}
\end{equation}
where $N^c$ and $S$ each contain two SM singlet fermions. For
$\mu=0$, the singlets can be assigned opposite lepton numbers.
For $\|m_D\|\ll\|M\|$ and $\|\mu\|\ll\|M\|$, the leading
light-neutrino mass matrix is
\begin{equation}
M_\nu = m_D M^{-T}\mu M^{-1} m_D^T + \mathcal{O}(\mu^3).
\label{eq:Mnu}
\end{equation}
The first term is the leading contribution in the small parameters
$m_D/M$ and $\mu$, and higher-order terms in either expansion are not
displayed.

We assume a flavor structure in which, in the lepton-number-conserving
limit,
\begin{equation}
\begin{aligned}
M &= M_0\mathbf{1}_2, \\
m_D &= m_0 V^*,
\end{aligned}
\label{eq:texture}
\end{equation}
where $V=(u_2,u_3)$, and $u_2$ and $u_3$ are the second and third
columns of the observed PMNS matrix. We take $M_0$ and $m_0$ to be real
and positive. For the lepton-number-violating matrix, assume
\begin{equation}
\mu = \mu_0^{\mathrm{eff}}
\begin{pmatrix}
C_P^{\mathrm{eff}}\epsilon_X & 0 \\
0 & 1
\end{pmatrix},
\label{eq:mu}
\end{equation}
where $\mu_0^{\mathrm{eff}}>0$, $C_P^{\mathrm{eff}}$ is a
dimensionless coefficient and $\epsilon_X>0$ is a hidden-sector ratio.
%The texture and the independent lepton-number-violating entry $\mu_{22}=\mu_0^{\mathrm{eff}}$ are assumptions.

Substituting Eqs.~\eqref{eq:texture} and~\eqref{eq:mu} into
Eq.~\eqref{eq:Mnu}, and diagonalizing $M_\nu$ by a Takagi decomposition,
we obtain the mass eigenvalues
\begin{equation}
\begin{gathered}
m_1 = 0, \qquad
m_2 = m_*|C_P^{\mathrm{eff}}|\epsilon_X, \qquad
m_3 = m_*,
\end{gathered}
\label{eq:masses}
\end{equation}
where $m_* = m_0^2\mu_0^{\mathrm{eff}}/M_0^2$, at the order of
Eq.~\eqref{eq:Mnu}. We assume
$0<|C_P^{\mathrm{eff}}|\epsilon_X<1$ so that these labels correspond to
normal ordering. At leading order, the suppression enters the mass ratio
linearly:
\begin{equation}
\frac{m_2}{m_3}=|C_P^{\mathrm{eff}}|\epsilon_X.
\label{eq:linear-transfer}
\end{equation}
From this equation, we can see that only the ratio
$\mu_{11}/\mu_{22}$ enters the mass ratio, with the overall
normalization absorbed into $\mu_0^{\mathrm{eff}}$.

As motivation for a possible form of $\epsilon_X$, consider a
hypothetical hidden sector with effective gauge structure
\begin{equation}
U(1)_{\mathrm{em}}\times U(1)_X,
\label{eq:gauge}
\end{equation}
where the singlets $S$ and $N^c$ are neutral under $U(1)_X$. Assume
that the low-energy dynamics is described by the massless one-flavor
Schwinger model with coupling $g_2$, so that
$m_{\mathrm{Sch}}^2=g_2^2/\pi$~\cite{Schwinger,Coleman}.
For a compact transverse space of area $A_\perp$, define
$M_c\equiv A_\perp^{-1/2}$. We further assume the matching relation
$g_2=g_X M_c$, with $g_X$ the corresponding dimensionless coupling,
and work in the regime $m_{\mathrm{Sch}}\ll M_c$.

This model has a chiral condensate proportional to its mass scale.
Assume that the coupling to the four-dimensional sector is described by
an effective condensate
\begin{equation}
\langle\bar\psi_X\psi_X\rangle_{4D}
\simeq c_X\,m_{\mathrm{Sch}}M_c^2,
\end{equation}
where $c_X$ is an undetermined matching coefficient and $\psi_X$ is
the hidden fermion in the four-dimensional description. Consider the
schematic lepton-number-violating portal
\begin{equation}
\mathcal{O}_{\mathrm{portal}}
=
C'_P\,\frac{\bar S_1^c S_1\,\bar\psi_X\psi_X}{M_*^2},
\label{eq:portal}
\end{equation}
where $S_1$ is the singlet field associated with the $(1,1)$ entry.
The portal coefficient is a lepton-number-violating spurion. It gives
parametrically
\begin{equation}
\mu_{11}\sim c_X C'_P
\frac{m_{\mathrm{Sch}}M_c^2}{M_*^2}
\equiv C_P^{\mathrm{bare}}\epsilon_X\mu_{\mathrm{ref}},
\end{equation}
where $\mu_{\mathrm{ref}}\equiv M_c^3/M_*^2$,
$\epsilon_X\equiv m_{\mathrm{Sch}}/M_c$, and
$C_P^{\mathrm{bare}}\equiv c_X C'_P$, with normalization factors
absorbed into $c_X$. The assumed coupling matching gives
\begin{equation}
\epsilon_X=\frac{g_X}{\sqrt{\pi}}.
\label{eq:epsilonX}
\end{equation}
We parameterize the independent entry as
$\mu_{22}=\kappa\mu_{\mathrm{ref}}$ with $\kappa>0$, so that
$\mu_0^{\mathrm{eff}}=\kappa\mu_{\mathrm{ref}}$ and
$C_P^{\mathrm{eff}}\sim C_P^{\mathrm{bare}}/\kappa$.
Its lepton-number-violating origin is not specified. Matching the
normal-ordering mass ratio in Eq.~\eqref{eq:massratio} requires
\begin{equation}
|C_P^{\mathrm{eff}}|\,g_X=e.
\end{equation}
This matching condition is a key assumption of the present toy model.
%This matching condition is imposed rather than derived; a complete model would need to specify the matching scale and renormalization conventions.

%In particular, a four-dimensional Dirac fermion on a flat torus with periodic boundary conditions generally produces two two-dimensional Dirac zero modes, rather than the single flavor assumed above. The zero-mode spectrum, possible gauge-field zero modes, boundary conditions, and a consistent coupling to the observed four-dimensional sector, including the normalization in Eq.~\eqref{eq:portal}, therefore remain to be constructed; these issues can change the dynamics and condensate.

\section{Discussion and conclusions}
\label{sec:conclusions}

In this letter, we have proposed the phenomenological relation
$\Delta m_{21}^{2}/|\Delta m_{31}^2|=4\alpha_{\rm em}$.
For normal neutrino mass ordering, the predicted ratio differs from
the JUNO central value by approximately $0.87\%$ and is consistent with the current $1\sigma$ uncertainty (about $0.6\sigma$). We have also presented a possible toy-model realization of this relation
based on an inverse seesaw and an assumed Schwinger-like hidden sector. The relation can be accommodated within this
framework under additional assumptions, notably the matching condition
$|C_P^{\mathrm{eff}}|g_X=e$, which is imposed rather than derived. The zero-mode spectrum, lepton-number violation, and matching to a
four-dimensional theory remain open.

%Improved oscillation data and their joint likelihood can test the relation more stringently.
This relation may be only a first-order approximation (as in the toy model of this letter), and the difference between its prediction and experiment may be accounted for by higher-order approximations.

%If the residual difference is not statistical, it may originate from higher-order corrections.

\section*{Acknowledgments}
The author thanks Yang Yu for his generous help in improving this article.
This work is supported by the National Key R\&D Program of China (Grant No. 2022YFF0503304), the National Natural Science Foundation of China (Grant Nos. 12373002, 12220101003, 11773075), the Youth Innovation Promotion Association of Chinese Academy of Sciences (Grant No. 2016288).

\end{document}